# Néel-vector control of electrical transport in altermagnetic MnTe

Fuyun Lv, Jingfeng Wang, Shengxiang Liu, Huijun Liu[*]

*Key Laboratory of Artificial Micro- and Nano-Structures of Ministry of Education and School of Physics, Wuhan University, Wuhan 430072, China*

$\alpha$-MnTe is an altermagnetic semiconductor with spin-split energy bands, and the electronic states near the valence-band maximum are particularly sensitive to the orientation of the Mn moments. Here we demonstrate how this sensitivity affects the thermoelectric properties of altermagnetic MnTe by combining first-principles calculations of electron-phonon scattering with Boltzmann transport theory. For the two in-plane orientations of the Néel vector, we obtain nearly the same *p*-type power factor despite the different numbers of hole pockets near the $\Gamma$ point. A much larger change occurs when the Néel vector is aligned along the *c* axis, where the spin-orbit coupling raises the upper valence band at the A point and the corresponding holes have a larger in-plane velocity weight and a longer effective relaxation time. Although the Seebeck coefficient decreases, the enhancement in electrical conductivity leads to an increase of more than a factor of two in the peak power factor along the $x$ direction. At 300 K, the *p*-type figure of merit along the $x$ direction increases from 0.5 to 1.1, which is comparable to that of *n*-type value of 1.3.

## 1. INTRODUCTION

Thermoelectric (TE) conversion offers a promising strategy to improve overall energy efficiency by capturing and recovering otherwise wasted heat from industrial processes, vehicle exhaust, electronic devices and other heat sources. Featuring direct heat-electricity interconversion without moving parts, TE materials present compelling advantages for solid-state power generation and refrigeration. The efficiency of TE materials is governed by the dimensionless thermoelectric figure of merit, $ZT = S^2\sigma T/(\kappa_{\mathrm{e}} + \kappa_{\mathrm{l}})$, where $S$ and $\sigma$ respectively denote the Seebeck coefficient and electrical conductivity, $T$ represents the absolute temperature, and $\kappa_{\mathrm{e}}$ and $\kappa_{\mathrm{l}}$ correspond to the electronic and lattice contributions to the thermal conductivity, respectively. Maximizing thermoelectric performance requires a large power factor

[*]Author to whom correspondence should be addressed. Electronic mail: phlhj@whu.edu.cn

($PF = S^2\sigma$) in conjunction with a low thermal conductivity. However, it remains a major challenge to significantly enhance the $ZT$ values due to the inherent trade-off between the lattice thermal conductivity, the electrical conductivity, and the Seebeck coefficient.

An attractive feature of α-MnTe as a thermoelectric semiconductor is the presence of several valence-band maxima within a narrow energy range. At a fixed hole concentration, bringing these maxima closer in energy can shift the chemical potential toward the valence-band edge and thereby increase the Seebeck coefficient. This consideration has motivated the use of chemical substitution to improve the thermoelectric properties of MnTe through valence-band convergence [1]. The proximity of the band maxima also makes their relative contributions to electronic transport sensitive to small changes in the band structure. In magnetically ordered MnTe, such changes can arise even at fixed composition. Below its Néel temperature of approximately 310 K, α-MnTe adopts a collinear magnetic structure in which the Mn moments are parallel within each basal plane and antiparallel in adjacent planes. The two Mn sublattices of the NiAs structure are related by a screw rotation. As a consequence, the cancellation of their magnetic moments is compatible with a momentum-dependent splitting of the spin bands, a characteristic feature of altermagnetism [2]. When the spin-orbit coupling (SOC) is taken into account, the band dispersion further depends on the direction of the staggered moments relative to the crystallographic axes. Of particular interest for hole transport are the valence states near the Γ and A point. The symmetry analysis of Takahashi et al. [3] shows that the number of hole pockets around the Γ point depends on the direction of the Néel vector within the basal plane. The splitting of the valence states at the A point is especially sensitive to a rotation of the moments out of the plane [4,5]. These two ways of modifying the valence-band edge need not have the same effect on the power factor. While a large valley multiplicity generally favors the Seebeck coefficient, the electrical conductivity depends on the dispersion of the individual valleys and on the probability of scattering between them.

In this work, we use the two inequivalent in-plane orientations [110] and [210] to examine how a change in the number of hole pockets affects the power factor of $\alpha$-MnTe. A comparison with [001] reveals how the shift of the valence-band maximum from near the Γ to A point affects the electronic transport. By evaluating the carrier relaxation times for each magnetic order, we find that the largest improvement in *p*-type transport occurs when the holes populate the more dispersive states near the A point, and how it depends on the direction of the current and on the hole concentration.

## 2. COMPUTATIONAL METHODS

The electronic structures were calculated within density functional theory as implemented in the Vienna *Ab-initio* Simulation Package [6]. We employed the generalized gradient approximation of Perdew, Burke, and Ernzerhof [7] and sampled the Brillouin zone with a $13 \times 13 \times 9$ $k$-point mesh. The on-site interaction between Mn $3d$ electrons was described within the Dudarev approach [8], with $U = 5$ eV and $J = 1$ eV, giving an effective interaction of 4 eV. The SOC was explicitly included for all the three orientations of the Néel vector.

To account for variations in the scattering rate among electronic states, we evaluated the relaxation time of each Bloch state within the self-energy relaxation-time approximation [9]. Denoting the initial state by $i = (n, \mathbf{k})$ and final by $j = (m, \mathbf{k} + \mathbf{q})$, we write the electron-phonon scattering rate as

$$\frac{1}{\tau_i} = \frac{2\pi}{\hbar} \sum_{m\nu\mathbf{q}} w_{\mathbf{q}} \left| g_{ji}^{\nu} \right|^2 \left[ (N + 1 - f_j)\delta(\Delta E - \hbar\omega) + (N + f_j)\delta(\Delta E + \hbar\omega) \right] \tag{1}$$

where $g$ is the matrix element for scattering by a phonon of wave vector $\boldsymbol{q}$ and branch $\nu$, $\Delta E = \varepsilon_i - \varepsilon_j$, and $f_j$ is the occupation of the final electronic state. The terms proportional to $N + 1 - f_j$ and $N + f_j$ describe phonon emission and absorption, respectively. Here, $N$ is the Bose-Einstein occupation of the phonon mode with frequency $\omega$. Within semiclassical Boltzmann theory, the electrical conductivity, the Seebeck coefficient, and the electronic thermal conductivity along a given direction $\alpha$ follow from the moments of the transport distribution,

$$L_{\alpha}^{(r)} = \frac{1}{V} \sum_{i} w_{\mathbf{k}} v_{i\alpha}^2 \tau_i (\varepsilon_i - \mu)^r \left( -\frac{\partial f_i}{\partial \varepsilon_i} \right) \tag{2}$$

$$\sigma_{\alpha\alpha} = e^2 L_{\alpha}^{(0)}, \quad S_{\alpha\alpha} = -\frac{L_{\alpha}^{(1)}}{eTL_{\alpha}^{(0)}}, \quad \kappa_{e,\alpha} = \frac{1}{T}\left[ L_{\alpha}^{(2)} - \frac{\left(L_{\alpha}^{(1)}\right)^2}{L_{\alpha}^{(0)}} \right] \tag{3}$$

where $V$ denotes the unit-cell volume, $w_{\mathbf{k}}$ are the normalized integration weights, and $e$ is the magnitude of the electron charge. The velocity component along $\alpha$ is proportional to the derivative of the band energy with respect to the corresponding component of $k$. Since the band edges shift upon rotation of the moments, the chemical potential $\mu$ was determined separately for each configuration at a specified temperature and carrier concentration.

## 3. RESULTS AND DISCUSSION

As shown in Fig. 1(a), α-MnTe crystallizes in the hexagonal NiAs-type structure with space group $P6_3/mmc$ (No. 194), in which each Mn atom is octahedrally coordinated by six neighboring Te atoms. The Mn atoms form triangular lattices within the basal plane, with successive Mn layers separated by Te layers along the $c$ axis. The optimized lattice constants are $a = b = 4.10$ Å and $c = 5.24$ Å for the nonmagnetic (NM) state, and $a = b = 4.23$ Å and $c = 6.86$ Å for the ferromagnetic (FM) state. For the altermagnetic (AM) state, the experimental lattice constants of $a = b = 4.15$ Å and $c = 6.71$ Å were adopted for all the Néel-vector orientations.

Figures 1(b)–1(d) show the calculated band structures of the NM, FM, and AM states, respectively. In the NM state, several bands cross the Fermi level, indicating metallic behavior. For the FM state, a gap opens in one spin channel while the other remains metallic, making MnTe a half-metal. In contrast, the AM state is semiconducting, with a band gap of 0.69 eV for the Néel vector along [210] direction. We therefore focus on how the Néel-vector orientation affects the electronic structure and thermoelectric transport of AM MnTe.

Figures 2(a)–2(c) illustrate the three Néel-vector orientations considered here. The Mn moments are parallel within each basal plane and antiparallel in adjacent planes. For the [110] orientation, the moments point toward nearest-neighbor Mn atoms in the same plane. For the [210], they point midway between two adjacent nearest-neighbor

directions. A 60° rotation about the $c$ axis relates [110] to [100] orientations. These two choices of Néel-vector axis yield equivalent band structures under the corresponding rotation of the wave vectors. The third orientation, [001], is perpendicular to the basal plane. As shown in Figs. 2(f) and 2(g), the location of the valence-band maximum (VBM) differs for the two in-plane Néel-vector orientations. For the [110] orientation, the valence-band edge at the A point lies above the local maximum along Γ–K direction, whereas for the [210] orientation, the valence-band maxima along Γ–K direction and in the vicinity of the A point are nearly equal in energy. However, the SOC reduces the rotational symmetry of the electronic structure for an in-plane Néel vector, so the three Γ–K directions are no longer equivalent. As illustrated in Fig. 2(e), the Γ–K path adopted in Figs. 2(f) and 2(g) corresponds to the $\Gamma–\mathrm{K}_1$, which is parallel to the [110] direction. We therefore examine the band dispersions along all three $\Gamma–\mathrm{K}_i$ ($i$=1, 2, 3) directions to locate the VBM. Figure 2(i) shows that for the [110] orientation, the two uppermost valence bands remain degenerate along the $\Gamma–\mathrm{K}_1$ direction, whereas a pronounced splitting occurs along the $\Gamma–\mathrm{K}_2$ and $\Gamma–\mathrm{K}_3$, raising the upper branches above the valence-band edge at the A point. Fig. 2(j) shows that for the [210] orientation, the degeneracy is lifted along all the three directions. The splitting is considerably larger along $\Gamma–\mathrm{K}_2$ than those along either $\Gamma–\mathrm{K}_1$ or $\Gamma–\mathrm{K}_3$. Consequently, the VBM is located slightly away from the Γ point for both in-plane orientations. In the low-density limit, the corresponding Fermi surfaces calculated by Takahashi et al. [3] consist of four and two hole pockets around the Γ point for the [110] and [210] orientations, respectively. These distinct patterns of band splitting are consistent with the magnetic symmetries associated with the two Néel-vector orientations shown in Figs. 2(a) and 2(b).

A more pronounced change takes place when the Mn moments are rotated toward the $c$ axis. As seen in Fig. 2(h), the four uppermost valence bands at the A point split into two well-separated doublets, with the upper doublet lying above the local valence-band maxima near the Γ point. This behavior can be understood from the Te $p_x$ and $p_y$ character of the states at the A point [4]. Within this orbital subspace, the component of the orbital angular momentum along the $c$ axis has a finite matrix element between the two orbitals, whereas the in-plane components do not. Consequently, the orbital degeneracy is lifted to first order in SOC for moments along $c$. On the other hand, the conduction-band minimum (CBM) remains near the K point, with little change in its dispersion for all the three orientations. We therefore expect the effect of rotating the Néel vector to be most evident in $p$-type MnTe. The band structures alone do not establish which orientation maximizes the power factor for holes. The multiple pockets near the $\Gamma$ point favor a large Seebeck coefficient, whereas the more dispersive upper branch near the A point favors electrical conduction along the $x$ direction.

To account for possible intervalley scattering and differences in the deformation potentials of degenerate valence bands, we calculated energy-resolved relaxation times directly from the electron-phonon matrix elements using Eq. (1). Figure 3 shows the power factors along the $x$ and $z$ directions as functions of carrier concentration at 300 K. It is found that the $p$-type power factors for the [110] and [210] orientations are similar over a wide range of hole concentrations despite the different numbers of hole pockets near the $\Gamma$ point. Along the $x$ direction, the respective maxima are approximately 4.1 and 3.7 mW m$^{-1}$ K$^{-2}$, both appear near a carrier concentration of $2 \times 10^{19}$ cm$^{-3}$. For the [001] orientation, the power factor exceeds both values at much lower concentration ($\sim 3 \times 10^{18}$ cm$^{-3}$) with a peak of 9.6 mW m$^{-1}$ K$^{-2}$. Such a value exceeds those for the [110] and [210] orientations by factors of approximately 2.3 and 2.6, respectively. Beyond the peak, the power factor drops sharply and at sufficiently high hole concentrations, the [001] orientation yields the lowest power factor along the $x$ direction. The advantage of [001] near the optimum hole concentration is specific to transport along the $x$ direction. As shown in Fig. 3(c), the largest $p$-type power factors along the $z$ direction occur for the [110] and [210], with peak values of about 5~6 mW m$^{-1}$ K$^{-2}$. Figures 3(b) and 3(d) reveal less dependence of the $n$-type power factor on the Néel-vector orientation, consistent with the similar conduction bands in Figs. 2(f)–2(h). The peak values nevertheless differ appreciably between the $x$ and $z$ directions, reaching about 12 and 18 mW m$^{-1}$ K$^{-2}$, respectively.

To understand both the enhancement and the subsequent decrease of the $p$-type power factor for the [001] orientation, we examine the electrical conductivity and Seebeck coefficient along the $x$ direction, as shown in Figs. 4(a) and 4(b). At a given hole concentration, the Seebeck coefficient is smaller for the [001] than for the [110] or [210], which is consistent with the greater energy separation between the maxima near the $\Gamma$ point and the valence-band edge for the [001]. Near the power-factor maximum, the higher electrical conductivity for the [001] compensates for the reduction in $S_{xx}$. With further hole doping, $S_{xx}$ for the [001] becomes vanishing. The quadratic dependence of the power factor on $S_{xx}$ accounts for the rapid decrease seen in Fig. 3(a), even though $\sigma_{xx}$ continues to increase.

The large difference in $\sigma_{xx}$ raises the question of how much of the enhancement can be attributed to the dispersion of the upper valence band at the A point. According to Eqs. (2) and (3), the contribution of each state to $\sigma_{xx}$ depends on its squared velocity component along the $x$ direction and its relaxation time. To separate these contributions, we calculated the velocity weight and the corresponding weighted mean relaxation time at 300 K by

$$D_x = \frac{1}{V} \sum_{b,\mathbf{k}} W_{x,b\mathbf{k}} \tag{4}$$

$$\tau_{\mathrm{eff},x} = \left( \sum_{b,\mathbf{k}} W_{x,b\mathbf{k}} \tau_{b\mathbf{k}} \right) / \left( \sum_{b,\mathbf{k}} W_{x,b\mathbf{k}} \right) \tag{5}$$

where $\tau_{b\mathbf{k}}$ is the state-resolved relaxation time, and $W_{x,b\mathbf{k}} = w_{\mathbf{k}} v_{x,b\mathbf{k}}^2 \left( -\partial f / \partial E \right)_{E=E_{b\mathbf{k}}}$ is the state-resolved transport weight. Here, $w_{\mathbf{k}}$ is the Brillouin-zone integration weight, $v_{x,b\mathbf{k}}$ is the $x$ component of the group velocity, and $f$ is the Fermi-Dirac distribution. Its energy derivative is evaluated at the energy of each electronic state, with the chemical potential determined by the specified carrier concentration and temperature. Equations (2)–(5) thus give the longitudinal conductivity as $\sigma_{xx} = e^2 D_x \tau_{\mathrm{eff},x}$. Fig. 4(c) shows the velocity weight $D_x$ normalized to its value for the [210] oriention at each hole concentration, while Figure 4(d) shows the effective relaxation time $\tau_{\mathrm{eff},x}$. Both quantities are larger for the [001] orientation than for the [110] or [210] throughout the concentration range considered. Together, they account for the higher electrical conductivity along the $x$ direction for the [001] orientation. The band structures in Figs. 2(f)–2(h) help explain the larger group velocities for the [001]. For this orientation, the SOC lifts the upper doublet at the A point above the local maxima near the $\Gamma$ point, resulting in a more dispersive valence-band edge.

Two effects may contribute to the longer effective relaxation time for the [001] orientation. First, the reduced valley multiplicity near the VBM may limit intervalley scattering by reducing the number of energetically accessible final states for holes near the band edge. Second, Fig. 2(h) shows a large SOC-induced splitting between the two valence-band doublets at the A point. This separation may reduce the number of phonon-assisted transitions between the doublets that satisfy energy conservation. As the hole concentration increases, the chemical potential moves deeper into the valence bands, making more electronic states available for scattering. Both mechanisms may therefore become less effective in suppressing carrier scattering, consistent with the diminishing differences in effective relaxation time among the three orientations shown in Fig. 4(d).

To assess how the Néel-vector orientation affects the thermoelectric performance, we now evaluate the dimensionless $ZT$ of $\alpha$-MnTe, by combining our calculated electronic transport coefficients and the lattice thermal conductivity reported previously [10]. We focus on the ordered phase at 300 K, just below the Néel temperature of approximately 310 K [2]. Figure 5 presents the predicted $ZT$ as a function of carrier concentration for both $p$- and $n$-type MnTe with different Néel-vector orientations. The maximum $ZT$ values and the corresponding optimal carrier concentrations are also summarized in Table 1. A comparison of Figs. 3(a) and 5(a) shows that for the [001] orientation, the $p$-type $ZT$ along the $x$ direction peaks at a lower hole concentration than that of the power factor. As the hole concentration rises from $1.6 \times 10^{18}$ to about $3 \times 10^{18}$ $cm^{-3}$, the increase in the power factor is insufficient to offset the increase in the thermal conductivity. The peak $ZT$ along the $x$ direction reaches 1.1 for the [001] orientation, more than twice the value of 0.5 for both the [110] and [210] orientations. As can be seen from Table 1, the optimum hole concentration for the [001] orientation is lower by nearly an order of magnitude than the corresponding concentrations for the [110] and [210] orientations. In contrast, the peak $ZT$ is only 0.1 for [001] along the $z$ direction, as compared with 0.5 for the [110] and 0.4 for the [210] orientation. On the other hand, for the $n$-type MnTe, the larger power factor along the $z$ direction might suggest a higher $ZT$. Fig. 5(b) shows that the peak values are nevertheless comparable along the $x$ and $z$ directions, with a slight advantage along the $x$ direction. For all the three orientations, the optimized $ZT$ of 1.3 can be reached along the $x$ direction at $2.0 \times 10^{18}$ $cm^{-3}$ and, and 1.2 along the $z$ direction at $3.2 \times 10^{18}$ $cm^{-3}$. Thus, for the Néel vector along the [001] orientation, comparable TE performance can be simultaneously achieved for the $p$- and $n$-type MnTe at similar carrier concentrations, which is very favorable in designing good thermoelectric device.

## 4. SUMMARY

In summary, we have investigated the influence of the Néel-vector orientation on the thermoelectric properties of altermagnetic α-MnTe using first-principles calculations and Boltzmann transport theory. The sensitivity of hole transport to the Néel-vector orientation can be traced back to the close competition between the valence states near the band edges. Rotating the moments from the [110] to [210] orientation changes the number of hole pockets near the Γ point but has relatively little effect on the power factor. A substantially larger effect arises when the moments are aligned along the $z$ direction, as the spin-orbit splitting at the A point gives rise to a more dispersive valence-band edge and the effective carrier relaxation time increases. For the [001] direction, holes near the A point have large velocities along the $x$ direction and long relaxation times. Near the optimum hole concentration, the increase in electrical conductivity compensates for the decrease in the Seebeck coefficient. At 300 K, the optimized $p$-type $ZT$ reaches 1.1 along the $x$ direction, close to the $n$-type value of 1.3. The enhancement is most pronounced at relatively low hole concentrations and is reversed for transport along the $z$ direction. Our results suggest that controlling the Néel vector in altermagnetic systems can provide a promising strategy to tune the TE performance more effectively.

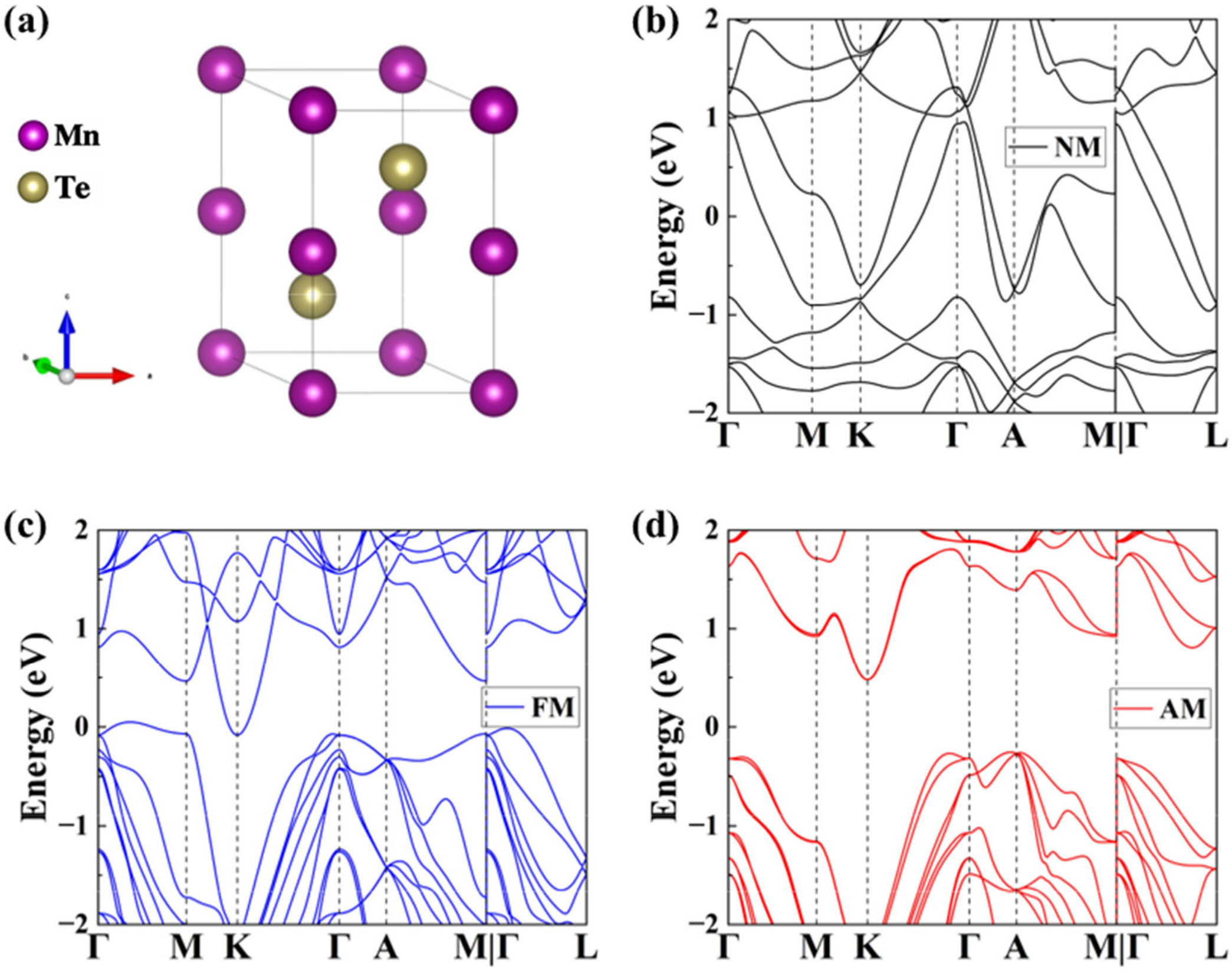

**Figure 1.** (a) Crystal structure of $\alpha$-MnTe. The electronic bands for the (b) nonmagnetic, (c) ferromagnetic, and (d) altermagnetic configurations. The Néel vector in (d) lies along the [210] direction.

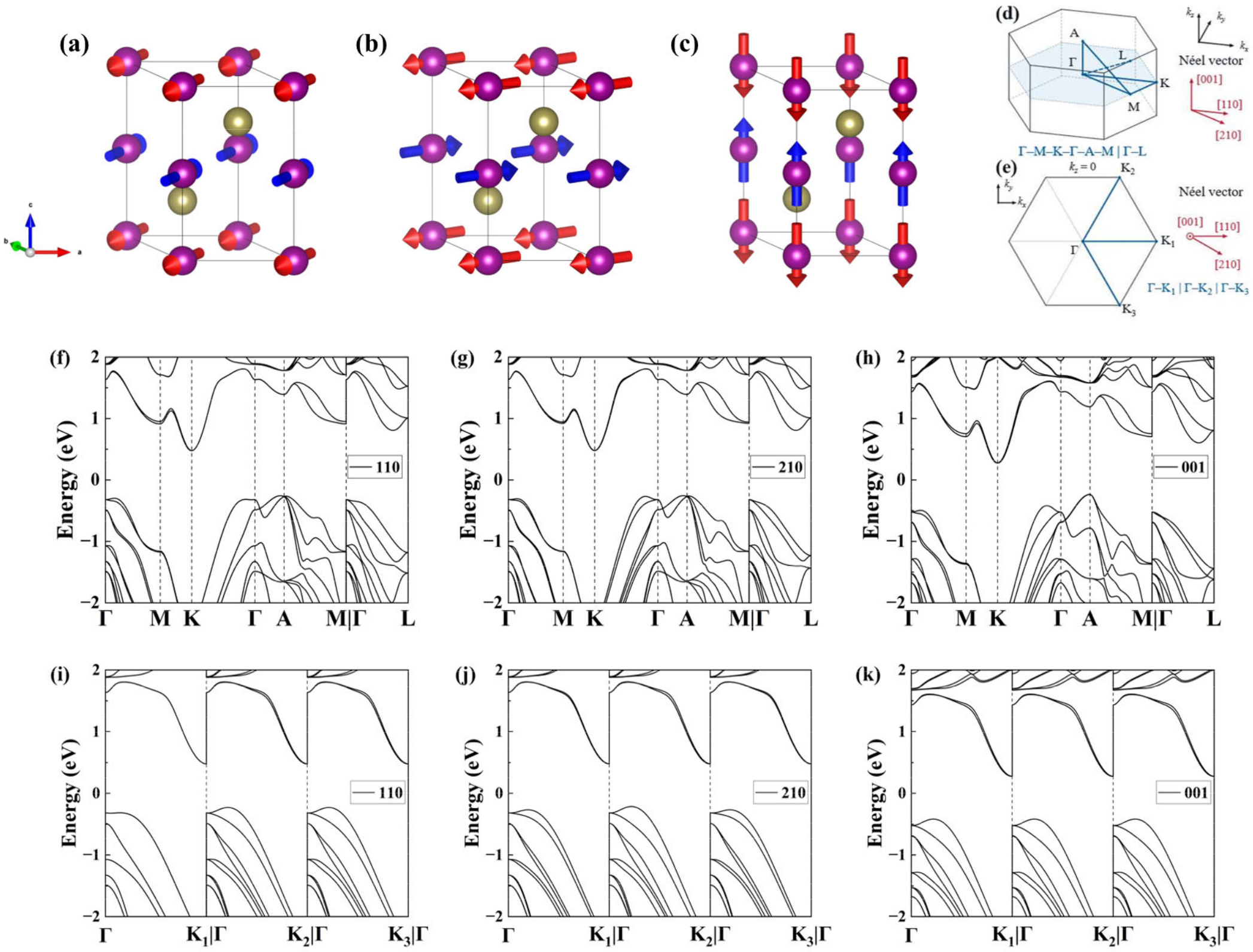

**Figure 2.** Néel-vector orientations and band dispersions. (a)–(c) correspond to Mn moments along the [110], [210], and [001] directions, respectively. (d) gives three-dimensional Brillouin zone and (e) shows three radial cuts in the basal plane. (f)–(h) plots bands along the path in (d). (i)–(k) correspond bands along the $\Gamma–K_1$, $\Gamma–K_2$, and $\Gamma–K_3$ directions.

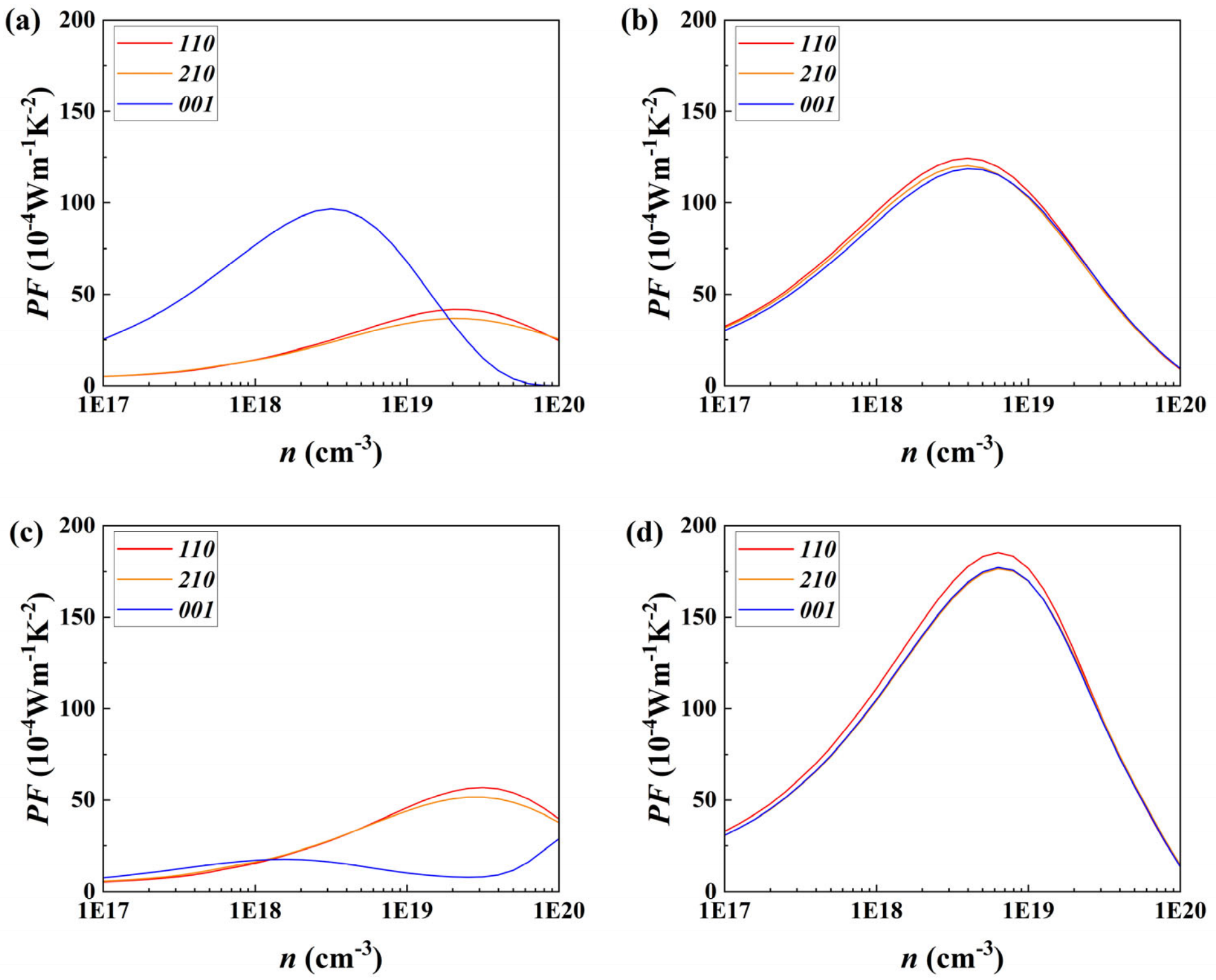

**Figure 3.** Power factor at 300 K as a function of carrier concentration for (a) holes along the $x$ direction, (b) electrons along the $x$ direction, (c) holes along the $z$ direction, and (d) electrons along the $z$ direction.

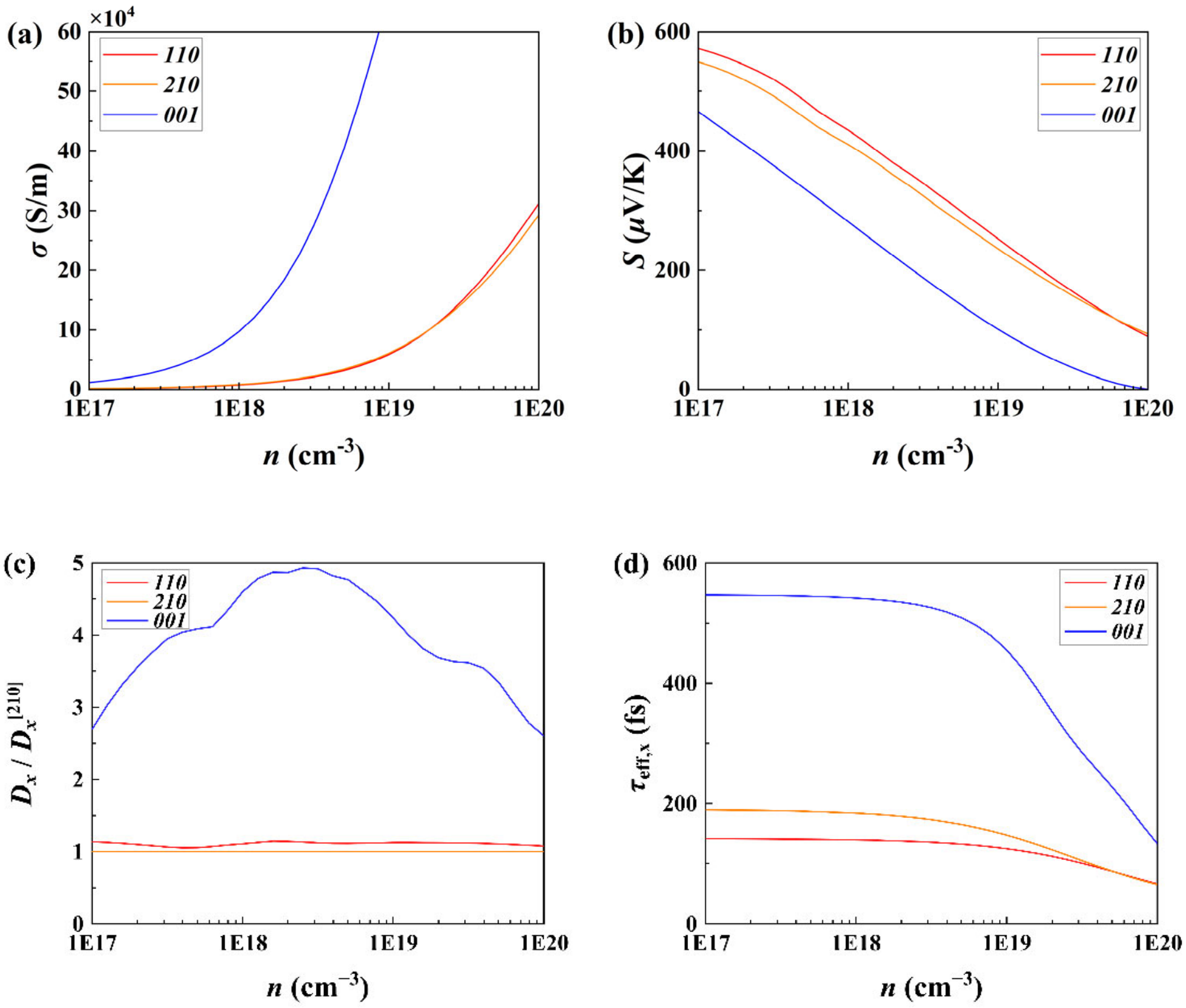

**Figure 4.** Hole transport properties along the $x$ direction at 300 K. (a) Electrical conductivity, and (b) Seebeck coefficient, (c) Velocity weight normalized to its value for the [210] orientation at each hole concentration, and (d) Effective relaxation time.

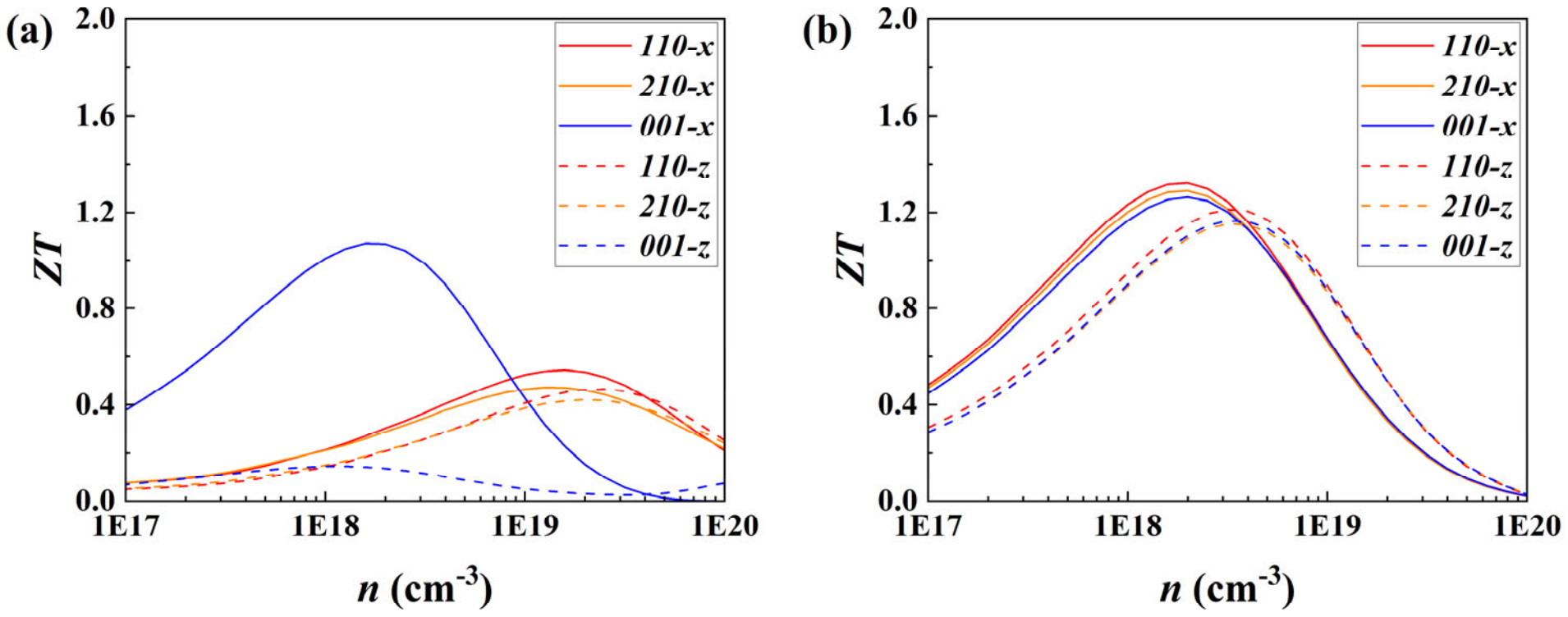

**Figure 5.** Predicted $ZT$ value at 300 K for (a) holes and (b) electrons. Solid and dashed lines indicate transport along the $x$ and $z$ directions, respectively.

**Table 1.** Peak $ZT$ and corresponding hole ($n_{\mathrm{h}}$) or electron ($n_{\mathrm{e}}$) concentration (in units of $10^{19}$ $\mathrm{cm}^{-3}$) at 300 K.

| **Néel vector** | **Axis** | $n_{\mathrm{h}}$ | ***ZT* (holes)** | $n_{\mathrm{e}}$ | ***ZT* (electrons)** |
| --- | --- | --- | --- | --- | --- |
| [110] | $x$ | 1.58 | 0.5 | 0.20 | 1.3 |
| [110] | $z$ | 2.51 | 0.5 | 0.32 | 1.2 |
| [210] | $x$ | 1.26 | 0.5 | 0.20 | 1.3 |
| [210] | $z$ | 2.00 | 0.4 | 0.32 | 1.2 |
| [001] | $x$ | 0.16 | 1.1 | 0.20 | 1.3 |
| [001] | $z$ | 0.13 | 0.1 | 0.32 | 1.2 |